\documentclass[conference]{IEEEtran}

\usepackage{listings} 
\usepackage{xcolor}   
\usepackage{mdframed} 
\usepackage{booktabs} 
\usepackage{url}      

\definecolor{light-gray}{gray}{0.95} 
\newcommand{\code}[1]{\textsf{\footnotesize{}#1}} 

\begin{document}

\title{Precheck: Promoting Assertions to Contracts in Java}

\author{
  \IEEEauthorblockN{Martin P. Robillard and Edwin Kim}
  \IEEEauthorblockA{\textit{School of Computer Science} \\
\textit{McGill University}\\
Montr\'{e}al, QC, Canada\\
robillard@acm.org, edwin.kim@mail.mcgill.ca}}

\maketitle

\begin{abstract}
   Many developers use assertions to specify constraints on how a method can be used. Such tacit constraints are not necessarily documented, and may rely on private structures that prevent validation by client code. We present Precheck, a static analysis tool to detect leading assertions in Java source code and convert them into proper interface contracts. Precheck identifies assert statements at method entry points, checks whether the expression they evaluate is accessible to client code, and injects a statement describing the precondition in the method's header documentation. Precheck is open source and available as a Maven plugin for integration as part of a project's build cycle. With Precheck, developers can obtain additional value from assertions by systematically promoting them to interface contracts.
\end{abstract}


\section{Introduction}

In software development, many functions or methods are defined such that their execution is only valid if some preconditions are respected. In object-oriented programming, common preconditions include constraints on the values of arguments passed to a method and constraints on the state of the object that is the target of the invocation. Well-known examples from the Java class library include the constraint not to pass a negative value to \code{List\#get(int)} and not to call \code{getFirst()} on an empty \code{List}. Both scenarios would result in an unchecked exception being raised, potentially crashing the execution. Internally, such preconditions can be checked by a method's implementation in a variety of ways. However, producing quality code also requires that the author of the client code be aware of the constraints in the first place. While the two examples above are obvious, some preconditions are much less so. For example, in Java, it is not valid to call \code{initCause} twice on an instance of \code{Throwable}. In this context, the question is thus, how to specify preconditions and account for them during development. The concept of \textit{design by contract} refers to systematic attempts to answer this question \cite{Meyer1992}.

Proposals to support design by contract in Java can be traced back almost to the birth of the technology~\cite{iContract, jContractor}. Since then, many systems and tools have been proposed, none of which has gained unanimous, or even widespread, adoption. With the inclusion of type annotations in Java 5, annotation systems have proliferated, with at least seven different annotation systems available simply to specify the nullability of variables~\cite{SONullAnnotations}. Although there are attempts at unification~\cite{JSpecify}, any given framework still involves adding a dependency to a library to a project. Also, many preconditions are specified informally through documentation, input validation code~\cite{MF2023a}, or the use of assertions.

We developed a static analysis tool for Java to explore how we can bridge the gap between the encoding of tacit preconditions in code and contract specifications in interfaces. The tool, called Precheck, is packaged as a Maven plugin that detects \textit{leading assertions} in the methods of a project, analyzes their quality, and injects comments in the Javadoc blocks of the methods to document the precondition they encode. Precheck is available as a free and open source project~\cite{Precheck}. 

\section{Motivation}
\label{s:Motivation}

Developers often encode preconditions on the execution of methods tacitly using basic programming language mechanisms such as library methods or assert statements~\cite{CDO2015a}. Listing~\ref{lst:list-get} shows the implementation of method \code{get} of the JDK class \code{ArrayList}. This method checks the validity of the argument index through a call to the library method \code{checkIndex}. In turn, \code{checkIndex} uses an internal class \code{Preconditions}, confirming that the check reflects a precondition on the execution of a method.

\begin{lstlisting}[caption={Method \code{ArrayList\#get} in the JDK25}, label={lst:list-get}]
  public E get(int index) {
        Objects.checkIndex(index, size);
        return elementData(index);
    }
\end{lstlisting}

Another common practice for specifying preconditions is the insertion of \textit{leading assertions} at the beginning of methods. A leading assertion is simply any assertion preceded by only the method entry point or other leading assertions (i.e., without intervening logic). Leading assertions often map directly to preconditions. For example, the OpenJDK project uses this practice extensively for non-API code. Listing~\ref{lst:file-const} shows a private constructor of the public type \code{File}. Although the two leading assertions clearly represent preconditions, they are not documented as such in the existing header documentation.

\begin{lstlisting}[caption={Method \code{ArrayList\#get} in the JDK25}, label={lst:file-const}]
/**
 * Internal constructor for already-normalized pathname
 * strings. The parameter order is used to disambiguate
 * this method from the public(File, String) constructor.
 */
private File(String child, File parent) {
  assert parent.path != null;
  assert (!parent.path.isEmpty());
  this.path = FS.resolve(parent.path, child);
  this.prefixLength = parent.prefixLength;
}
\end{lstlisting}

\begin{table*}[h!]
\centering
\caption{Notable Open Source Projects that Incorporate Leading Assertions in Method Implementations (as of 7 October 2026)}
\label{t:NotableProjects}
\begin{tabular}{lrrrrrrrr}
\toprule
                     &                &                    & \multicolumn{6}{c}{\textbf{Methods with Leading Assertions}} \\  \cmidrule(lr){4-9} \textbf{GitHub Path} & \textbf{Stars} & \textbf{Commit ID} & 
                     \multicolumn{1}{c}{\textbf{Total}} & 
                     \multicolumn{1}{c}{\textbf{Public}} & 
                     \multicolumn{1}{c}{\textbf{Protected}} & 
                     \multicolumn{1}{c}{\textbf{Default}} & 
                     \multicolumn{1}{c}{\textbf{Private}} & 
                     \multicolumn{1}{c}{\textbf{w/ Inaccess.}}\\ \midrule 
oracle/graal     & 21\,726 & 7d9d392  & 6674 & 3542 (53.1\%)  & 697 (10.4\%) & 1252 (18.8\%) & 1183 (17.7\%) & 1945 (29.1\%)\\
apache/netbeans  &   3139  & c52929d  & 5148 & 2818 (54.7\%)  & 130 (2.5\%)  & 759 (14.7\%) & 1441 (28.0\%) & 875 (17.0\%)\\
openjdk/jdk      & 23\,409 & 51d43c0  & 1308 & 400 (30.6\%)   & 56 (4.3\%)   & 404 (30.9\%) & 448 (34.3\%) & 445 (34.0\%)\\
apache/cassandra & 10\,114 & e27ee64  &  841 &  544 (64.7\%)  & 37 (4.4\%)   & 102 (12.1\%) & 158 (18.8\%) & 285 (33.9\%)\\ 
netty/netty      & 35\,062 & 014ef8d  &  286 & 81 (28.3\%)    & 36 (12.6\%)  & 90 (31.5\%) & 79 (27.6\%) & 131 (45.8\%)\\
\bottomrule
\vspace{2mm}
\end{tabular}
\end{table*}

Numerous major projects besides the JDK also follow this practice. Table~\ref{t:NotableProjects} shows statistics on the use of leading assertions by five notable Java open source projects. We identified these projects by searching GitHub for non-fork Java repositories with at least one (non-bot) contribution in the last year, sorting them by star count, and parsing a sample of 20 Java files to detect leading assertions. For projects with at least one leading assertion in the sample, we executed the detection analysis on all source files in the project. We then manually selected the five projects in Table~\ref{t:NotableProjects} for illustration purposes. For each of the five sample projects, we report the GitHub path, number of stars as of 7 October 2026, commit hash of the version we analyzed, and total number of methods with leading assertions that we detected. We also provide a breakdown in terms of the visibility of each method with leading assertions. Finally, we report the number of methods with at least one leading assertion that uses a non-public field or method. 

Listing~\ref{lst:graal}, from the GraalJVM GitHub repository, shows another example of a method that includes leading assertions. In this case, the \code{assert} statement indicates a compound precondition. Despite the fact that the method is public, the precondition is not documented. Furthermore, it refers to two private fields of the class, making it necessary to trace the corresponding getter methods to write client code that can verify whether the precondition holds.

\begin{lstlisting}[caption={Method \code{Timer\#lastStoppedNanoTime()} of the GraalJVM}, label={lst:graal}]
public long lastStoppedNanoTime() {
  assert startedAtLeastOnce && !running:"Timer not stopped";
  return lastStoppedNanos;
}
\end{lstlisting}

The examples and data above demonstrate how developers routinely add code to verify preconditions without necessarily promoting them to the level of proper documented contracts in the interface specification. The opposite practice, to specify contracts without necessarily checking them, also occurs. For instance, a GitHub code search can readily identify over 1 million files with the custom Javadoc tag \code{@pre} (for \textit{precondition}). Many such precondition descriptions, however, do not have any code to verify them. In fact, with a documentation-only approach, the risk is that one can simply author preconditions that are difficult or even impossible to check unambiguously, such as ``the object must be initialized''. Even in the case where a precondition is both checked and implemented, the two constructs can drift and become inconsistent~\cite{NHS2022a}.

In brief, the current situation shows a gap between the necessity to specify preconditions and the support available for this practice. Existing approaches based on annotation processing introduce a source code dependency (see Section~\ref{s:relwork}), which may constitute an adoption barrier. We developed Precheck as a way to assess, through field use, how much value can be derived from expressing preconditions solely as leading assertions in Java methods, without the need for an additional code dependency.

\section{Precheck}

Precheck is a static analysis tool for Java packaged as a Maven plugin. Conceptually, the tool proceeds in three steps. First, it parses Java source code files and detects leading assertions. Second, it analyzes the detected leading assertions. Finally, it acts on the result of the analysis based on the tool's user-specified configuration. 

\subsection*{Deployment and User Experience}

Precheck is freely available as an open source project hosted on Codeberg~\cite{Precheck}. To install the tool, it is only necessary to clone the repository and run \code{mvn install} at the root of the project. Precheck will then be installed as a local Maven plugin and ready for use within other projects. As for any Maven plugin, target projects can use Precheck in three different modes that differ in terms of the coupling required with the tool. Detailed instructions for each mode are available online.

\begin{itemize}
\item \textit{Manual use as an external tool.} Once installed, Precheck can be run on any local directory as an external tool using the fully-qualified name of the plugin, with the configuration details provided as command-line arguments. This mode of operation introduces \textit{no coupling whatsoever} between a target project and Precheck. 
\item \textit{Manual use as a dependency.} A dependency to the Precheck plugin can be added to the target project's \code{pom.xml} file for manual execution of the single Precheck \code{apply} goal. This mode introduces \textit{minimal coupling} between a target project and Precheck because uninstalling Precheck will not break the build. The main benefit of this mode of operation is that executing the tool is greatly simplified: the user configuration can be specified in the \code{pom.xml} file, which reduces the command to \code{mvn precheck:apply}.
\item \textit{Automated use as part of the build process.} It is also possible to integrate Precheck to the target project's build lifecycle through appropriate instructions in the \code{pom.xml} file. This allows for the systematic collection of execution logs and/or the use of Precheck's as a quality gate for the project. However, in this mode the target project requires Precheck to be available for the build to complete.
\end{itemize}

\subsection*{Features and Configuration}

The initial release of Precheck (v0.1) incorporates a \textit{visibility analysis} as a proof of concept. For each detected leading assertion, the tool determines whether any symbol used in the expression that forms the \code{assert} statement has private visibility, and can issue a warning if so. The rationale behind this analysis is that for precondition specifications to be effective, client code should be able to guard against violations using public interfaces. As Precheck evolves, we are planning to add additional precondition quality analyses. For example, an analysis to check the consistency of leading assertions across overriding implementations of a method.

In addition to quality analysis of leading assertions, Precheck supports \textit{Javadoc injection}. For each leading assertion, Precheck can automatically update the Javadocs of the method to reflect the precondition. This feature frees developers from having to write redundant documentation, and ensures that the documentation remains consistent with any precondition expressed as a leading assertion.

Various aspects of Precheck can be configured by users:

\begin{itemize}
\item Javadoc injection can be enabled or disabled; 
\item Preconditions injected in Javadocs can be wrapped within \code{\{@code\}} tags or not; 
\item The logging done by the tool can be set to a verbose mode, which produces a detailed report of all the leading assertions detected; 
\item It is possible to control which methods are analyzed based on their visibility (e.g., \code{public}, \code{private}, ...);
\item Any file or directory can be explicitly excluded from analysis. 
\end{itemize}

We are also planning to add a \textit{fails on warning} option to better support using Precheck as a quality gate in the build lifecycle of target projects.

\subsection*{Static Analysis}

The Precheck plugin detects all Java sources file within a target project and parses each file into an abstract syntax tree (AST) using the JavaParser library~\cite{JavaParser}. The execution then traverses the AST to visit \textit{applicable} method declaration and constructor declaration nodes. Applicable methods (and constructors) are those of non-local classes whose visibility is included for analysis in the configuration. Finding leading assertions within applicable methods consists of querying the AST for the body of the method and including all \code{assert} statements until a different type of statement is found.

Once the list of leading assertions is obtained, both the precondition quality analysis and the Javadoc injection feature proceed as AST analysis and transformation algorithms whose details are publicly available in the source code of Precheck~\cite{Precheck}. An important design principle regarding the Javadoc injection feature, however, is that of \textit{code perturbation minimization}. Essentially, we designed the feature to minimize changes to source code files to only reflect updates originating from the precondition injection. This way, applying code differencing or version control tools before and after running Precheck avoids any non-essential changes~\cite{KR2011}.

\section{Related Work}
\label{s:relwork}

Our work on Precheck integrates decades-long efforts at strengthening interfaces in object-oriented development. Over the years, such efforts have been undertaken under different overlapping banners that include \textit{design by contract}~\cite{Meyer1992}, \textit{behavioral interface specifications}~\cite{HLL2012}, and \textit{object protocol specification}~\cite{BRB2000a}. The concept of a precondition permeates these efforts. Within the Java technology ecosystem, a plethora of tools has been proposed to allow the specification of preconditions and, in some cases, to offer some guarantees that they are respected in a given context. The tools proposed span the full range of the tradeoff between the complexity of the specification language and the extent of the verification it supports. At one end, we have early tools such as jContractor~\cite{jContractor}, which allowed users to express specifications in plain Java code. At the other end, we have the OpenJML program verification tool~\cite{OpenJML}, which supports static verification at the cost of authoring detailed specifications in a dedicated language (the Java Modeling Language~\cite{LBR2006}). Somewhere in the middle, we find annotation processors that can analyze code to check specific types of preconditions.

In its design philosophy, Precheck is akin to jContractor in that it aims to ``not require any special tools such as modified compilers, runtime systems, modified JVMs, or pre-processors''~\cite[p.176]{jContractor}. However, jContractor was proposed before the introduction of \code{assert} statements in Java, and much of its functionality actually consists in replicating their behavior through the injection of run-time checks using reflection. To achieve this purpose, it required linking to a special library and writing pre- and post-conditions as separate methods: both non-trivial perturbations to a code base. Precheck modernizes the idea by directly leveraging asserts, eliminating any requirement for external dependencies, and doing additional checking of the quality of the preconditions.

Although their aim is different, it is also worth mentioning the role of \textit{annotation processors}, such as NullAway~\cite{NullAway} or the CheckerFramework~\cite{CheckerFramework}, in improving the quality of Java interfaces. Such tools require developers to add annotations in Java code, which can then be checked by a separate tool as part of the build. A typical example is to annotate method parameters with \code{@Nullable} if null values are allowed, and to exclude them otherwise (or vice-versa with \code{@NotNull}). Such specifications constitute a form of precondition. JSpecify is an annotation library that can be used to help improve the interoperability of annotation checking tools~\cite{JSpecify}. In contrast to Precheck, annotation processors support program verification, but they are limited to a small set of predefined conditions and require annotation of the code and a dependency to an annotation library.

As we showed in Section~\ref{s:Motivation}, the practice of using leading assertion to encode preconditions is already widespread, which argues for the wide applicability of Precheck. Still, some projects use other idioms, such as helper methods or exception handling, to encode precondition checks in method implementations. Precheck and similar tools can thus be complemented by work on static analysis techniques to detect latent preconditions in existing code. We previously developed Prex, a tool-supported static analysis approach to extract explicit precondition checks from Java source code and convert them into precondition descriptors~\cite{ZR2026a}. Prex detects preconditions expressed using a variety of programming idioms in addition to leading assertions. Earlier, Marcilio and Furia proposed WIT, a tool that identifies the conditions leading to exceptions being raised in Java methods~\cite{MF2023a}. In many cases, such conditions can be mapped to precondition violations. Techniques such as these can be used to renovate a code base to turn tacit precondition specifications into leading assertions, which would then be systematically analyzed as preconditions by Precheck.

\section{Conclusion}

Assertions are added to many code bases as they help with code understanding and fault detection. We developed Precheck to investigate whether \textit{leading assertions} in Java methods can provide additional value as a basis for enhancing interfaces with behavioral specifications. To this end, Precheck detects leading assertions, evaluates some of their qualities, and automatically injects them as comments in header documentation. Precheck is designed to be usable with minimal adoption friction, such as requirements for external libraries or a specialized run-time environment. We contribute Precheck to support both research and practice. In future work, we hope to deploy it in longitudinal field studies of assertions use in open-source Java projects. In the meantime, Precheck is already used as part of its own development cycle, and it is ready for integration in external projects. By providing immediate return on the investment of adding assertions in Java methods, we hope to encourage the growth of systematic practices for behavioral interface specification and a corresponding increase in code quality.

\section*{Acknowledgements}
The content of this manuscript consists exclusively of original material created by the authors without the use of generative artificial intelligence tools. This work
was funded by the Natural Sciences and Engineering Research Council of Canada (NSERC).

\bibliographystyle{IEEEtran}
\bibliography{references}

@article{Meyer1992,
  author={Meyer, Bertrand},
  journal={{IEEE} Computer}, 
  title={Applying 'design by contract'}, 
  year={1992},
  volume={25},
  number={10},
  pages={40-51},
  doi={10.1109/2.161279}}

@inproceedings{CDO2015a,
  author={Casalnuovo, Casey and Devanbu, Prem and Oliveira, Abilio and Filkov, Vladimir and Ray, Baishakhi},
  booktitle={Proceedings of the 37th IEEE/ACM International Conference on Software Engineering}, 
  title={Assert Use in {GitHub} Projects}, 
  year={2015},
  volume={1},
  number={},
  pages={755-766},
  doi={10.1109/ICSE.2015.88}}

@misc{SONullAnnotations,
	title={Which {@NotNull} {Java} annotation should {I} use?},
	author={{Stack Overflow Contributors}},
	year={2011},
	note={Verified 2026-10-02},
	url={https://stackoverflow.com/questions/4963300}
}

@misc{ZR2026a,
	title={Pattern-Based Precondition Inference from Method Implementations},
	author={Tommy Zhou and Martin P. Robillard},
	year={2026},
	month={Oct},
	howpublished={arXiv Preprint},
	url={https://arxiv.org/abs/2610.24204}
}

@article{LBR2006, 
 	title={Preliminary Design of {JML}: A Behavioral Interface Specification Language for {Java}}, 
	volume={31}, 
	number={3}, 
	journal={Software Engineering Notes}, 
	author={Gary T. Leavens and Albert L. Baker and Clyde Ruby}, 
	year={2006}, 
	month=may, 
	pages={1--38}
}

@misc{OpenJML,
	title={{JavaParser} Home},
	author={{OpenJML Contributors}},
	year={2026},
	url={https://www.openjml.org/},
	note={Verified 2026-10-09}
}

@misc{CheckerFramework,
	title={The {Checker Framework}},
	author={{Checker Framework Contributors}},
	year={2026},
	url={https://checkerframework.org/},
	note={Verified 2026-10-09}
}

@misc{Precheck,
	title={Precheck {Release} 0.3},
	author={Edwin Kim and Martin P. Robillard},
	year={2026},
	url={https://codeberg.org/mpr/Precheck}
}

@misc{JavaParser,
	title={{JavaParser} Home},
	author={{JavaParser Contributors}},
	year={2026},
	url={https://javaparser.org/}
}

@article{MF2023a, 
 	title={Lightweight precise automatic extraction of exception preconditions in {Java} methods}, 
	volume={29}, 
	ISSN={1573-7616}, 
	DOI={10.1007/s10664-023-10392-x}, 
	number={1}, 
	journal={Empirical Software Engineering}, 
	author={Marcilio, Diego and Furia, Carlo A.}, 
	year={2023}, 
	month=dec, 
	pages={30}
}

@inproceedings{KR2011,
  author={Kawrykow, David and Robillard, Martin P.},
  booktitle={Proceedings of the 33rd IEEE/ACM International Conference on Software Engineering}, 
  title={Non-essential changes in version histories}, 
  year={2011},
  pages={351-360},
  doi={10.1145/1985793.1985842}}

@misc{JSpecify,
	title={{JSpecify:} Standard Annotations for {Java} Static Analysis},
	author={{JSpecify Contributors}},
	year={2026},
	note={Verified 2026-10-02},
	url={https://jspecify.dev/}
}

@misc{NullAway,
	title={{NullAway:} NullAway: Fast Annotation-Based Null Checking for {Java}},
	author={{NullAway Contributors}},
	year={2026},
	note={Verified 2026-10-02},
	url={https://github.com/uber/NullAway}
}

@inproceedings{iContract,
author = {Kramer, Reto},
title = {{iContract}---The {Java(tm)} Design by Contract(tm) Tool},
year = {1998},
note = {13 pages},
booktitle = {Proceedings of the Technology of Object-Oriented Languages Conference}
}

@inproceedings{jContractor,
author="Karaorman, Murat
and H{\"o}lzle, Urs
and Bruno, John",
editor="Cointe, Pierre",
title="{jContractor}: A Reflective {Java} Library to Support Design By Contract",
booktitle="Proceedings of the 2nd International Conference on Meta-Level Architectures and Reflection",
year="1999",
volume=1616,
publisher="Springer",
series="Lecture Note in Computer Science",
pages="175--196"
}

@ARTICLE{NHS2022a,
  author={Nassif, Mathieu and Hernandez, Alexa and Sridharan, Ashvitha and Robillard, Martin P.},
  journal={IEEE Transactions on Software Engineering}, 
  title={Generating Unit Tests for Documentation}, 
  year={2022},
  volume={48},
  number={9},
  pages={3268-3279},
  doi={10.1109/TSE.2021.3087087}}

@inproceedings{BRB2000a, 
	title={Compiler and tool support for debugging object protocols}, 
	url={https://dl.acm.org/doi/10.1145/357474.355052}, 
	DOI={10.1145/357474.355052}, 
	booktitle={Proceedings of the 8th ACM SIGSOFT International Symposium on the Foundations of Software Engineering}, 
	author={Butkevich, Sergey and Renedo, Marco and Baumgartner, Gerald and Young, Michal}, 
	year={2000}, 
	month=nov, 
	pages={50–59}
}

@article{HLL2012, 
	title={Behavioral interface specification languages}, 
	volume={44}, 
	DOI={10.1145/2187671.2187678}, 
	number={3}, 
	journal={ACM Computing Surveys}, 
	publisher={Association for Computing Machinery}, 
	author={Hatcliff, John and Leavens, Gary T. and Leino, K. Rustan M. and Müller, Peter and Parkinson, Matthew}, 
	year={2012}, 
	month=6, 
	pages={1--58} 
}

\end{document}